\documentclass[conference]{IEEEtran}
\IEEEoverridecommandlockouts
\usepackage{cite}
\usepackage{amsmath,amssymb,amsfonts}
\usepackage{algorithmic}
\usepackage{graphicx}
\usepackage{textcomp}
\usepackage{booktabs}
\usepackage{xcolor}
\usepackage{bbm}
\usepackage{float}
\def\BibTeX{{\rm B\kern-.05em{\sc i\kern-.025em b}\kern-.08em
    T\kern-.1667em\lower.7ex\hbox{E}\kern-.125emX}}
\begin{document}

\title{Personalized and Efficient Speech Intelligence via Near-Sensor Hyperdimensional Computing}

\author{
\IEEEauthorblockN{Chenyu Ge\IEEEauthorrefmark{1},
Jinlin Wu\IEEEauthorrefmark{2},
Carlos Lazcano\IEEEauthorrefmark{1},
Brandon Sanchez\IEEEauthorrefmark{1},
Minxuan Zhou\IEEEauthorrefmark{2},
Xiaofan Yu\IEEEauthorrefmark{1}}
\IEEEauthorblockA{\IEEEauthorrefmark{1}University of California, Merced, CA, USA\\
Email: \{chenyuge, clazcano, bsanchez80, xiaofanyu\}@ucmerced.edu}
\IEEEauthorblockA{\IEEEauthorrefmark{2}Illinois Institute of Technology, Chicago, IL, USA\\
Email: jwu141@hawk.illinoistech.edu, mzhou26@illinoistech.edu}
}
\maketitle

\begin{abstract}
Next-generation on-device speech intelligence requires efficient personalization on resource-constrained devices. However, neural network-based models are computationally expensive to run on edge devices, while specialized ASICs offer limited flexibility for on-device personalization. In this paper, we propose an efficient, personalized speech intelligence framework based on near-sensor hyperdimensional computing (HDC). HDC is a brain-inspired computing paradigm that uses high-dimensional, low-precision vectors for learning and inference. Our framework encodes Mel features using a fixed, training-free encoder and supports personalization through gradient-free class hypervector updates. We further develop two near-sensor architectures based on ASIC and processing-in-memory (PIM). Across three speech benchmarks on a Raspberry Pi 4B, our method improves accuracy over a lightweight HDC baseline by up to 11.4\% and runs up to 2.5$\times$ faster than a CNN-based HDC baseline. With only eight labeled samples, personalization improves speaker-specific accuracy from 89.7\% to 95.7\%, with an overhead of only 8~ms beyond inference. The near-sensor ASIC and PIM designs achieve 5.3--59.0$\times$ speedups in end-to-end processing compared with the Raspberry Pi. Our analysis further reveals that HDC encoding dominates latency on the ASIC, whereas Mel feature preprocessing becomes the main bottleneck on PIM, highlighting the need for future algorithm--architecture co-design.
\end{abstract}

\begin{IEEEkeywords}
Hyperdimensional Computing, Keyword Spotting, Near-Sensor Computing, On-Device Personalization
\end{IEEEkeywords}

\section{Introduction and Related Work}
\label{sec:intro}
Speech intelligence enables devices to interpret spoken input and respond to users through voice-based interaction. Many speech recognition systems rely on cloud-based services, where audio is transmitted to remote servers for processing. However, cloud offloading introduces communication latency, dependence on network connectivity, and privacy concerns~\cite{chen2014smallfootprint}.

On-device speech intelligence avoids these issues by processing speech locally. However, an on-device voice interface must remain ready whenever the user speaks, which imposes strict latency and energy constraints on battery-powered devices. In this paper, we use keyword spotting (KWS) as an example application scenario for always-on speech intelligence. KWS detects a predefined set of keywords or short commands from incoming audio. The KWS output either completes a simple interaction directly or gates more expensive processing, which is activated only when needed~\cite{zhang2017helloedge}. For example, when a user says ``Hey Siri'' to a smartphone, the KWS system detects the wake word and triggers subsequent speech recognition. Because KWS runs continuously on smartphones, wearables, and Internet-of-Things devices, KWS is a representative and demanding workload for on-device speech intelligence.

Meeting these demands on resource-constrained hardware, however, is far from trivial. In particular, on-device speech intelligence faces two major challenges. First, voice characteristics, speaking styles, preferred commands, and acoustic environments vary across users, so models must be personalized rather than rely on a fixed configuration. For example, one user may say ``turn on the lights'' while another says ``lights on'' for the same action. Even the same user may speak faster or louder in a noisy room. Second, edge devices have limited computational, memory, and energy resources. For instance, the Raspberry Pi~4B~\cite{rpi4b} offers only a quad-core ARM CPU and a few gigabytes of memory, without a neural accelerator, and always-on operation further constrains its power budget. For always-on voice interfaces, processing incoming audio consumes energy even when no command is issued. Model compression such as quantization and pruning reduces the classifier cost~\cite{cheng2024pruning}, but acoustic feature extraction also incurs substantial computation and energy overhead~\cite{choi2025asapfe}. Efficient on-device speech intelligence therefore requires optimizing the entire processing pipeline rather than the classifier alone.

Existing approaches address only one of these two challenges. Neural-network-based KWS models, such as DS-CNN~\cite{zhang2017helloedge}, BC-ResNet~\cite{kim2021bcresnet}, and BiFSMNv2~\cite{qin2024bifsmnv2}, achieve high accuracy and support personalization~\cite{kim2019query,cioflan2026odda,xiao2025analytickws}. However, personalizing these models requires fine-tuning with stored activations and gradient computation~\cite{lin2022ondevice} or a pretrained neural feature extractor that runs for every input~\cite{kim2019query}, both of which are costly on resource-constrained devices. In contrast, specialized speech chips address the resource challenge by integrating feature extraction and classification into dedicated circuits~\cite{jssc2024nearmic,tan2025kwschip}, but are hard to personalize. Thus, neither line of work achieves personalization within the resource budget of an always-on device.

Closing this gap requires rethinking both where and how speech is processed. On the hardware side, near-sensor computing is a promising direction for addressing the resource challenge. In conventional von Neumann architectures, each audio sample passes through multiple processing stages, with repeated data transfers between memory and computation units that add energy and latency. Near-sensor computing places dedicated processing units next to the sensor, so that audio is processed before crossing the off-chip interfaces to the memory and processor~\cite{baek2025edge}. Candidate near-sensor platforms include embedded CPUs, ASIC accelerators, and processing-in-memory (PIM) architectures~\cite{zhang2017helloedge,chen2017eyeriss,shafiee2016isaac}. Embedded CPUs offer programmability, whereas ASIC and PIM designs trade generality for higher energy efficiency on specific operations. On the algorithm side, these platforms pay off only if both inference and personalization consist of simple, parallel operations that such hardware executes efficiently.

In this paper, we propose a personalized and efficient speech intelligence framework based on hyperdimensional computing (HDC) and designed for near-sensor deployment. HDC is a brain-inspired paradigm that represents data as high-dimensional, low-precision vectors, called hypervectors, and performs learning and inference with simple element-wise operations~\cite{kanerva2009hdc,rahimi2016hdc}. This property makes HDC well suited to both challenges. HDC trains a class hypervector for each class, which a few user samples can update without backpropagation~\cite{onlinehd}. HDC operations are also highly parallel and tolerate low precision, which fits near-sensor ASIC and PIM hardware~\cite{rahimi2016hdc,hdpim2024iccad}. However, existing speech HDC approaches face an accuracy--efficiency trade-off in their feature front end. SoundHD~\cite{wang2024soundhd} pairs MFCC features with HDC and is lightweight but less accurate, whereas FFT-CNN-HDC~\cite{yun2025audiohdc} improves accuracy with a CNN feature extractor that adds per-input latency. Our method keeps the front end both accurate and lightweight by encoding log-Mel features, which retain more spectral detail than MFCC, with a training-free random projection rather than a CNN.

To address both challenges and ease this trade-off, our framework includes three components: a lightweight front end, training-free personalization, and near-sensor hardware. First, to avoid running a pretrained neural feature extractor for every input, a fixed, training-free encoder maps log-Mel features into hypervectors through random projection. Second, to personalize to each user without gradient computation, the framework updates class hypervector in a single pass with only a few labeled user samples. Third, because even a lightweight algorithm is limited by data movement on a conventional processor, we map the entire pipeline, from Mel feature extraction to HDC classification, onto two near-sensor architectures based on ASIC and PIM, and analyze how the latency bottleneck shifts across platforms.

The main contributions of this work are as follows:
\begin{itemize}
    \item We propose a near-sensor HDC framework for personalized and efficient speech intelligence, which enables a device to personalize to a new user from a handful of utterances with negligible overhead beyond inference.

    \item We develop two near-sensor architectures based on ASIC and PIM that run the complete pipeline, including the Mel front end: the ASIC regenerates the projection weights on the fly instead of storing them, and PIM performs encoding and similarity search in ReRAM arrays. We find that the latency bottleneck shifts from HDC encoding on the ASIC to Mel preprocessing on PIM, motivating future algorithm--architecture co-design.
    
    \item On three speech benchmarks, our framework improves accuracy over the lightweight HDC baseline by up to 11.4\% and runs up to 2.5$\times$ faster than the CNN-based HDC baseline. With only eight labeled samples, personalization improves speaker-specific accuracy from 89.7\% to 95.7\%, and our near-sensor designs reduce end-to-end latency by up to 59.0$\times$ over an embedded CPU.
\end{itemize}

\section{Background}

\subsection{Problem Definition}
\label{sec:problem}

We consider the problem of personalized and efficient keyword spotting (KWS) on resource-constrained near-sensor devices. KWS assigns a command label from a predefined set of command classes $\mathcal{C}$ to an input speech waveform $\mathbf{s}$. Because users differ in voice characteristics and speaking styles and use their devices in diverse acoustic environments, a model trained on general data may perform poorly for individual users and requires personalization with a small amount of user-specific data. Both inference and personalization must remain lightweight on the device. We formulate the problem as follows.
(i) \textit{KWS:} Given a labeled training set $\mathcal{D}_{\text{train}} = \{(\mathbf{s}_i, y_i)\}_{i=1}^{N}$ with $y_i \in \mathcal{C}$, the goal is to learn a model $f$ that predicts the label $\hat{y} = f(\mathbf{s})$ of an unseen waveform $\mathbf{s}$. The model is evaluated on a held-out test set $\mathcal{D}_{\text{test}} = \{(\mathbf{s}_j, y_j)\}_{j=1}^{M}$ with accuracy
\begin{equation}
\text{Acc} = \frac{1}{M}\sum_{j=1}^{M} \mathbbm{1}\left[f(\mathbf{s}_j) = y_j\right],
\end{equation}
where $\mathbbm{1}[\cdot]$ is the indicator function.
(ii) \textit{Personalization:} Each user $u$ has a distinct personalized dataset $\mathcal{D}_u = \{(\mathbf{s}_k, y_k)\}_{k=1}^{K}$ collected from that user. Because $\mathcal{D}_u$ reflects the user's unique voice and speaking habits, its data distribution differs from that of the training set, i.e., $p(\mathcal{D}_u) \neq p(\mathcal{D}_{\text{train}})$, where $p(\cdot)$ denotes the underlying data distribution. The model is personalized on a subset $\mathcal{D}_u^{\text{pers}} \subset \mathcal{D}_u$, and speaker-specific accuracy is computed on the remaining subset $\mathcal{D}_u^{\text{test}} = \mathcal{D}_u \setminus \mathcal{D}_u^{\text{pers}}$ following Eq.~(1).
(iii) \textit{Efficiency:} We measure the end-to-end latency from the raw waveform to the predicted label.

\subsection{HDC Background}

HDC classification begins by encoding input features into hypervectors. The encoded hypervectors are then bundled by class label to construct class hypervectors. During inference, the hypervector of a query sample is compared with all class hypervectors using a similarity measure, and the most similar class is selected~\cite{rahimi2016hdc}.
HDC incorporates new labeled samples by updating class hypervectors through bundling, without backpropagation~\cite{onlinehd}. Training and inference rely only on vector aggregation and similarity computation, making HDC lightweight on resource-constrained platforms and well suited to dedicated ASIC and PIM hardware~\cite{rahimi2016hdc,heddes2024hdc,hdpim2024iccad}.

\section{Our Design}

\begin{figure*}[t]
    \centering
    \includegraphics[width=0.85\textwidth]{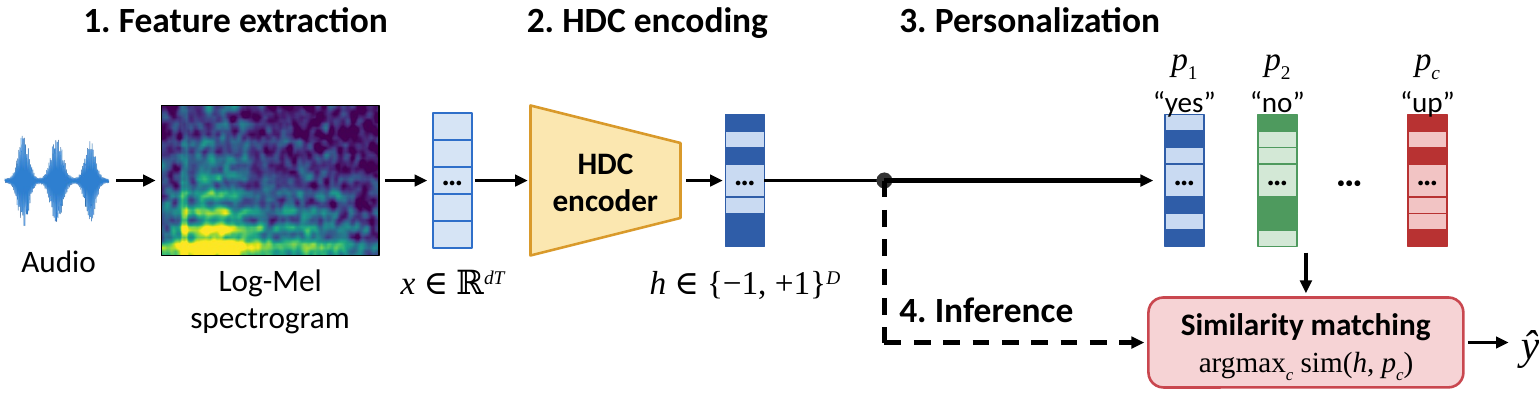}
    \caption{Overview of our design. The log-Mel spectrogram is mapped to a bipolar hypervector by a training-free HDC encoder and classified by cosine similarity to learned class hypervectors. Personalization updates the class hypervectors with a few user samples, without retraining the encoder.}
    \label{fig:framework}
    \vspace{-2pt}
\end{figure*}

Our design is motivated by the two challenges in Section~\ref{sec:intro}. Personalization must use only a few user samples without backpropagation, and the entire pipeline must consist of simple, hardware-friendly operations. We therefore keep the front end before the class hypervectors fixed, allowing personalization to update only the class hypervectors and share the same computation as inference. As shown in Fig.~\ref{fig:framework}, the framework consists of four stages. \textbf{(1) Feature extraction} converts the raw waveform into compact log-Mel features that retain the spectral cues that distinguish keywords. \textbf{(2) HDC encoding} maps these features to a bipolar hypervector $\mathbf{h}$ through a training-free random projection. \textbf{(3) Personalization} updates the class hypervectors with a few labeled user samples. \textbf{(4) Inference} predicts the class most similar to $\mathbf{h}$. Personalization and inference share stages 1 and 2 and differ only in how $\mathbf{h}$ is used to update or query class hypervectors. Both can therefore run on the same near-sensor hardware.
 
\subsection{HDC-based Training and Inference}
\label{sec:method}

\textbf{Feature Extraction:} Speech samples of the same keyword differ at the waveform level but share similar time-frequency patterns. We therefore convert the input waveform into a log-Mel spectrogram via the short-time Fourier transform (STFT), Mel filterbanks, and logarithmic compression, so that the subsequent random projection can preserve this similarity without a trained feature extractor. The spectrogram is then normalized to $[0,1]$ and flattened into $\mathbf{x} \in \mathbb{R}^{dT}$, where $d$ and $T$ are the numbers of Mel bands and frames.

\textbf{Encoding:} The feature vector $\mathbf{x}$ is then mapped into a $D$-dimensional bipolar hypervector through random projection followed by sign quantization:
\begin{equation}
\mathbf{h} = \mathrm{sgn}\!\left( \mathbf{W}\mathbf{x} \right), \quad \mathbf{h} \in \{-1,+1\}^{D},
\end{equation}
where $\mathbf{W} \in \mathbb{R}^{D \times dT}$ is a random projection matrix whose entries are drawn i.i.d.\ from the standard normal distribution $\mathcal{N}(0,1)$ and kept fixed after initialization, and $\mathrm{sgn}(\cdot)$ is applied element-wise, mapping positive values to $+1$ and non-positive values to $-1$. Since $\mathbf{W}$ is never updated, the encoder requires no training, and the quantized output allows subsequent operations to be carried out on bipolar vectors.

\textbf{Training and Personalization:} Each class $c$ is represented by a class hypervector $\mathbf{p}_c$, and $\mathrm{sim}(\mathbf{a},\mathbf{b}) = \mathbf{a}^{\top}\mathbf{b}/(\lVert\mathbf{a}\rVert\lVert\mathbf{b}\rVert)$ denotes cosine similarity. Personalization imposes two requirements: the class hypervectors must be updated in a single pass because user samples arrive one at a time and are not stored, and a few user samples must still change them meaningfully. Simple bundling meets the first requirement but not the second, because it weights all samples equally, so a few user samples barely affect class hypervectors accumulated from the training data. We therefore adopt OnlineHD~\cite{onlinehd}, which performs single-pass updates and weights each update by the sample's dissimilarity to its class hypervector. When a sample $\mathbf{h}$ with label $y$ is misclassified as $\hat{y}$, the class hypervectors are updated as follows:
\begin{align}
\mathbf{p}_{y} &\leftarrow \mathbf{p}_{y} + \eta\,\bigl(1 - \mathrm{sim}(\mathbf{h}, \mathbf{p}_{y})\bigr)\,\bar{\mathbf{h}}, \label{eq:update_true}\\
\mathbf{p}_{\hat{y}} &\leftarrow \mathbf{p}_{\hat{y}} - \eta\,\bigl(1 - \mathrm{sim}(\mathbf{h}, \mathbf{p}_{\hat{y}})\bigr)\,\bar{\mathbf{h}}, \label{eq:update_wrong}
\end{align}
where $\eta$ is the learning rate and $\bar{\mathbf{h}} = \mathbf{h}/\lVert\mathbf{h}\rVert$. The factor $1 - \mathrm{sim}(\cdot)$ enlarges the update for samples that differ from their class hypervector, so misclassified user samples have the largest effect. The same rule is used for offline training and personalization, where each user sample is processed once.

\textbf{Inference:} A query hypervector $\mathbf{h}$ is compared with all class hypervectors $\{\mathbf{p}_c\}_{c=1}^{C}$ and assigned to the most similar class:
\begin{equation}
\hat{y} = \arg\max_c \mathrm{sim}(\mathbf{h}, \mathbf{p}_c).
\end{equation}

\subsection{Hardware Mapping}
\begin{figure}[t]
    \centering
    \includegraphics[width=\columnwidth]{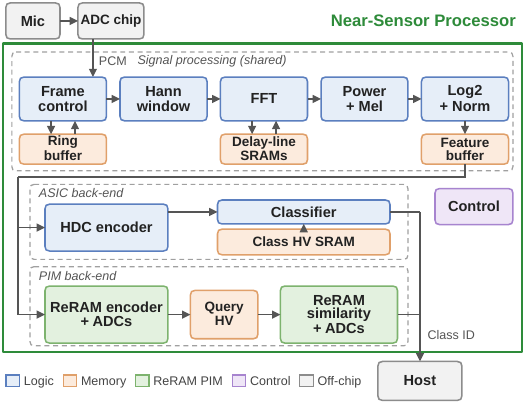}
    \caption{Our near-sensor processor architecture (HV: hypervector). A shared front end extracts log-Mel features, which are encoded and classified by either the ASIC back end, which regenerates the projection weights on the fly, or the PIM back end, which stores them in ReRAM arrays and computes in place.}
    \label{fig:arch}
    \vspace{-2pt}
\end{figure}
\begin{figure*}[t]
\centering
\setlength{\abovecaptionskip}{-4pt}
\includegraphics[width=0.85\textwidth]{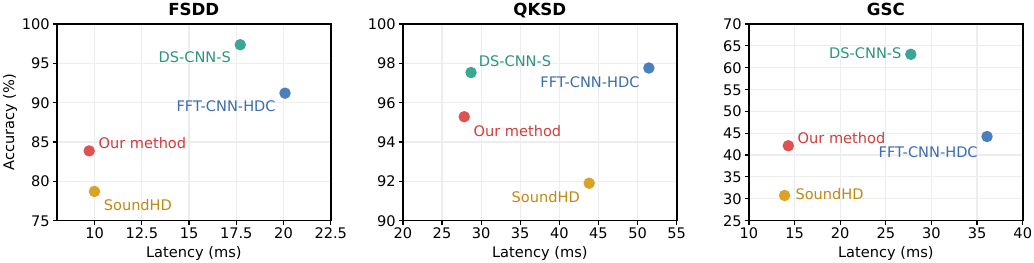}
\caption{Accuracy versus end-to-end latency of our method and the baselines on FSDD, QKSD, and GSC, measured on Raspberry Pi 4B.}
\label{fig:acc_lat}
\vspace{-2pt}
\end{figure*}

The algorithm above uses only simple operations, but a conventional processor still incurs energy and latency costs from data movement for every audio frame in an always-on interface. Near-sensor processing avoids this cost by running the pipeline next to the microphone~\cite{baek2025edge}. A key feature of our design is that every stage, from Mel feature extraction to classification, runs on near-sensor hardware, rather than the classifier alone. This full-pipeline mapping raises two design challenges. First, the Mel front end must keep up with streaming audio, so a shared digital front end computes log-Mel features as samples arrive. Second, the projection matrix $\mathbf{W}$ in Eq.~(2) is the largest data structure in the pipeline, and encoding uses it to multiply every input feature with every hypervector dimension, whereas classification only compares the query with a few class hypervectors. An embedded CPU must therefore repeatedly move $\mathbf{W}$ from main memory. We develop two back ends that eliminate this movement in opposite ways. The ASIC back end never stores $\mathbf{W}$: parallel lanes regenerate its entries on the fly with pseudo-random generators, and classification is fused with encoding. The PIM back end instead stores a binarized $\mathbf{W}$ and the class hypervectors in 1-bit ReRAM crossbars and computes in place~\cite{hdpim2024iccad}, so the weights never move. Fig.~\ref{fig:arch} shows both designs.

\section{Evaluation}
\subsection{Experimental Setup}

\textbf{Datasets.} We evaluate our design on three speech classification
benchmarks of increasing difficulty. The Free Spoken Digit Dataset
(FSDD)~\cite{jackson2017fsdd} contains spoken digits 0--9.
The Qualcomm Keyword Speech Dataset (QKSD)~\cite{kim2019query} contains four keywords; we use it for binary keyword spotting in Fig.~\ref{fig:acc_lat} and with all four keywords for personalization. Google Speech Commands v2
(GSC v2)~\cite{warden2018speech} contains 35 command words and represents
a realistic always-on keyword spotting workload. 

\textbf{Baselines.} We compare against three state-of-the-art approaches:
(1) DS-CNN-S~\cite{zhang2017helloedge}, a lightweight depthwise separable
CNN widely used for on-device keyword spotting;
(2) FFT-CNN-HDC~\cite{yun2025audiohdc}, which uses FFT-based CNN feature
extraction followed by HDC classification; and
(3) SoundHD~\cite{wang2024soundhd}, a resource-efficient sound
classification framework that combines MFCC features with HDC.

\textbf{Hardware platforms.} We measure software latency on a Raspberry Pi (RPi) 4B with a quad-core Arm Cortex-A72 CPU. For near-sensor hardware, we evaluate (i) an ASIC with logic in the ASAP7 7\,nm predictive PDK~\cite{vashishtha2017asap7} and SRAM modeled with P-CACTI~\cite{shafaei2014fincacti}, and (ii) a 32\,nm ReRAM-based PIM accelerator evaluated with the HDnn-PIM-Opt simulator~\cite{hdpim2024iccad}. Both operate under a 2\,mW power budget, with clock frequencies set to the maximum allowed by this budget after accounting for leakage.

\textbf{Metrics.} We report classification accuracy, per-sample end-to-end latency, and hardware power and area.

\subsection{Results}
We evaluate four aspects of our design: (1) the accuracy--latency
trade-off against existing methods on a commodity edge device,
(2) the end-to-end latency breakdown across RPi, ASIC, and PIM,
(3) the hardware implementation cost, and (4) on-device personalization.

\textbf{Accuracy--latency trade-off.} Fig.~\ref{fig:acc_lat} compares our method with the baselines on the RPi~4B. Our method achieves the lowest latency on FSDD and QKSD. Compared with SoundHD~\cite{wang2024soundhd}, the other lightweight HDC approach, our method improves accuracy on all three datasets by up to 11.4\% in absolute accuracy, at similar or lower latency. It also runs up to $2.5\times$ faster than FFT-CNN-HDC~\cite{yun2025audiohdc} and up to $1.9\times$ faster than DS-CNN-S~\cite{zhang2017helloedge}, with a moderate accuracy gap to these CNN-based models. Our method thus balances accuracy and latency well on a commodity CPU, and near-sensor hardware accelerates it further, as shown next.

\begin{figure}[H]
\centering
\includegraphics[width=\columnwidth]{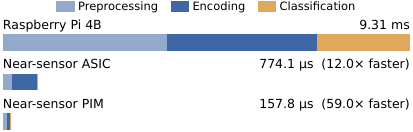}
\caption{End-to-end latency breakdown on FSDD across the Raspberry Pi 4B and the near-sensor ASIC and PIM designs.}
\label{fig:breakdown}
\vspace{-4pt}
\end{figure}

\textbf{Latency breakdown.} To identify where each design spends its time, Fig.~\ref{fig:breakdown} breaks down the end-to-end latency on FSDD into preprocessing, encoding, and classification, with both near-sensor designs operating under the same power budget. The ASIC achieves a $12.0\times$ speedup over the RPi~4B, but encoding still dominates its latency. This is because the ASIC has a limited number of parallel lanes and must therefore compute the hypervector dimensions over many sequential cycles. The PIM design achieves a $59.0\times$ speedup and shifts the bottleneck to preprocessing. Since the ReRAM crossbars compute the entire projection in only a few cycles, encoding and classification become nearly negligible, leaving the digital Mel front end as the slowest stage.

\textbf{Hardware cost.} Table~\ref{tab:hw} summarizes the estimated power, area, and end-to-end latency of both near-sensor designs. Both fit within 2\,mW and 4\,mm$^2$, practical for on-device deployment, and the same design serves all three tasks without hardware modification. The two designs reflect their complementary handling of $\mathbf{W}$: the ASIC avoids storing $\mathbf{W}$ and thus requires less area, whereas PIM stores $\mathbf{W}$ in ReRAM crossbars to avoid moving it, trading 19\% more area for higher speedups.

\begin{table}[t]
\centering
\caption{Estimated hardware cost and end-to-end latency of near-sensor
designs. Speedup is relative to the same pipeline on RPi~4B.}
\label{tab:hw}
\setlength{\tabcolsep}{5pt}
\setlength{\heavyrulewidth}{1.2pt}
\setlength{\lightrulewidth}{0.5pt}
\begin{tabular}{lcccc}
\toprule
 & \multicolumn{2}{c}{ASIC} & \multicolumn{2}{c}{PIM} \\
\cmidrule(lr){2-3} \cmidrule(lr){4-5}
Dataset & Latency ($\mu$s) & Speedup & Latency ($\mu$s) & Speedup \\
\midrule
FSDD          & 774.1   & 12.0$\times$ & 157.8 & 59.0$\times$ \\
QKSD          & 3,077.1 & 9.0$\times$  & 946.0 & 29.4$\times$ \\
GSC           & 2,704.9 & 5.3$\times$  & 507.5 & 28.2$\times$ \\
Power         & \multicolumn{2}{c}{2\,mW}  & \multicolumn{2}{c}{2\,mW}  \\
Area (mm$^2$) & \multicolumn{2}{c}{3.241} & \multicolumn{2}{c}{3.859} \\
\bottomrule
\end{tabular}
\end{table}

\textbf{Personalization.} We use the original four keywords of QKSD with speaker-disjoint 4-fold cross-validation, evaluating each speaker on utterances not used for personalization. With only two labeled utterances per keyword, personalization improves speaker-specific accuracy from 89.7\% to 95.7\% and substantially reduces the accuracy variation across speakers. Because personalization reuses the hypervectors already encoded during inference, the class hypervector update itself adds only about 8\,ms on the RPi~4B.

\section{Conclusion}
Next-generation on-device speech intelligence requires efficient personalization on resource-constrained devices. Existing neural-network KWS models are costly to personalize on device, while specialized KWS ASICs implement fixed models that are difficult to personalize. We proposed a personalized and efficient speech intelligence framework based on near-sensor HDC, which processes speech from Mel feature extraction to classification without a trained feature extractor and personalizes through gradient-free class hypervector updates. Personalization improves speaker-specific accuracy from 89.7\% to 95.7\% using only eight labeled samples, adding just 8~ms to inference latency. Our two near-sensor architectures, based on ASIC and PIM, reduce end-to-end latency by up to $59.0\times$ compared with an embedded CPU. Our analysis shows that the bottleneck shifts from HDC encoding on the ASIC to Mel preprocessing on PIM, highlighting the need for future algorithm--architecture co-design. 

\section*{Acknowledgments}
This research was supported by the Academic Senate Faculty Research Grant and startup funds at UC Merced. B. Sanchez was supported by the Workforce Innovation Program (WIP) at the Center for Information Technology Research in the Interest of Society and the Banatao Institute (CITRIS).

\bibliographystyle{IEEEtran}
\bibliography{references}

\end{document}